\documentclass[aps,pre,twocolumn,showpacs]{revtex4-2}
\usepackage{amsmath}
\usepackage{amssymb}
\usepackage{epsf}
\usepackage{graphicx}
\usepackage{color}
\begin{document}
\title{Phase transitions of centrally grafted copolymers and\\
formation of aggregates by the segments}
\author{Binghao Tian}
\email[E-mail: ]{btian@uga.edu}
\author{Michael Bachmann}
\email[E-mail: ]{bachmann@smsyslab.org}
\homepage[\\ Homepage: ]{http://www.smsyslab.org}
\affiliation{Soft Matter Systems Research Group, Center for
Simulational Physics, Department of Physics and Astronomy, University of 
Georgia, Athens, Georgia 30602, USA}
\date{\today}
\begin{abstract}
The branched copolymer-substrate system we investigate in this study  
represents 
a hybrid interface where the central monomer of a flexible polymer chain is 
grafted to a solid substrate. The presence of two subchains extending from 
the grafted 
monomer introduces additional structural complexity compared to end-grafted 
polymers. Different energy scales for interchain and intrachain 
monomer-monomer interactions cause even more heterogeneity. We 
employ the microcanonical inflection-point analysis method to study the phase 
behavior of a coarse-grained model for this system. For this 
purpose, extensive 
replica-exchange Monte Carlo simulations of the model were performed. 
Microcanonical statistical analyses of the entropy and its 
derivatives, combined with a detailed analysis of structural phase parameters, 
reveal distinct transitions between expanded, desorbed/adsorbed globular, and 
crystalline phases. This combined analysis uncovers the emergence  
of stable composite aggregates in several structural 
phases.
\end{abstract}
\maketitle 

\section{Introduction}
Flexible polymers, including thermoplastics and elastomers, exhibit  
tremendous potential in applications ranging from continuous health monitoring 
to soft robotics and targeted drug delivery~\cite{xu1,yin1}. Driven by 
advances in computational algorithms and hardware, molecular simulations have 
emerged as an indispensable tool for designing macromolecular architectures 
and probing the conformational phase behavior of these systems. Although 
all-atom models yield high-resolution insights into local structural dynamics, 
their computational cost restricts them to severely limited spatial and 
temporal scales~\cite{singh1,kmiecik1,vendruscolo1}. Conversely, 
coarse-grained models offer a highly efficient alternative that accesses 
broader thermodynamic timescales while preserving the essential energetic and 
conformational degrees of freedom. In this study, we employ a coarse-grained 
approach to more systematically elucidate the conformational properties and 
phase transitions of a flexible polymer centrally grafted to a homogeneous 
substrate.

In many bioengineering and nanotechnology applications, polymers are 
grafted  
to solid substrates to more precisely control adhesion properties. 
Examples include bioarrays for molecular sensing and specifically coated 
nanoparticles used for molecular transport. The phase 
behavior of end-grafted homopolymers and block copolymers has been extensively 
studied both by simulation and 
theory~\cite{moddel1,lima1,perelstein1}, as well as a rich collective behavior 
in many-chain 
copolymer systems. A variety of mixed and segregated surface structures have 
also 
been reported for Y-shaped polymer brushes for different grafting densities, 
grafting-point distributions, 
and solvent qualities~\cite{balazs1,shi1}.
However, the structural transitions governing thermodynamic properties 
of centrally grafted diblock copolymers remain largely unexplored. In this 
paper, we study the complex competition between interchain and 
intrachain monomer-monomer interactions and monomer-substrate attraction and 
investigate their collective impact on structure formation processes and 
conformational transitions. 

Conventionally, the phase behavior of coarse-grained polymer models is  
studied by means of canonical statistical analysis. However, the inherently 
finite size of single polymer chains induces significant surface effects that 
impact the polymer structures in the different phases. Consequently, the 
averaging procedure intrinsic to canonical analysis introduces 
ambiguities that render the unique identification of transition points 
difficult. Also, without the identification of adequate order parameters it 
is virtually impossible to detect 
higher-than-second-order transitions, which tend to play an important role in 
the phase structure of finite systems. To overcome these limitations, 
the generalized microcanonical inflection-point 
analysis~\cite{qb1} was introduced to  
provide a rigorous and consistent framework to unambiguously identify 
phase transitions in systems of any size. In this study, 
we combine massively parallel Monte Carlo simulations with the  
microcanonical inflection-point 
analysis to 
resolve transition signals up to fourth order in this system with high 
precision. Higher-order transitions often fill gaps in phase diagrams for 
systems of finite size~\cite{ab1} and can also be present in the thermodynamic 
limit~\cite{sb1}.

The paper is organized as follows. 
In Sec.~\ref{sec:modmeth} we introduce the coarse-grained, 
flexible copolymer-substrate model, the simulation 
methods, and the statistical 
analysis techniques. Section~\ref{sec:result} focuses on the results 
obtained by both microcanonical and canonical statistical analyses as well as 
the characterization of the distinct conformational phases of the system. 
Eventually, a summary of our findings is provided in 
Sec.~\ref{sec:sum}.
\section{Model and Methods}
\label{sec:modmeth}
\subsection{Coarse-grained model for a branched polymer
centrally grafted to a homogeneous substrate}
\begin{figure}
\centerline{\includegraphics[width=7.5cm]{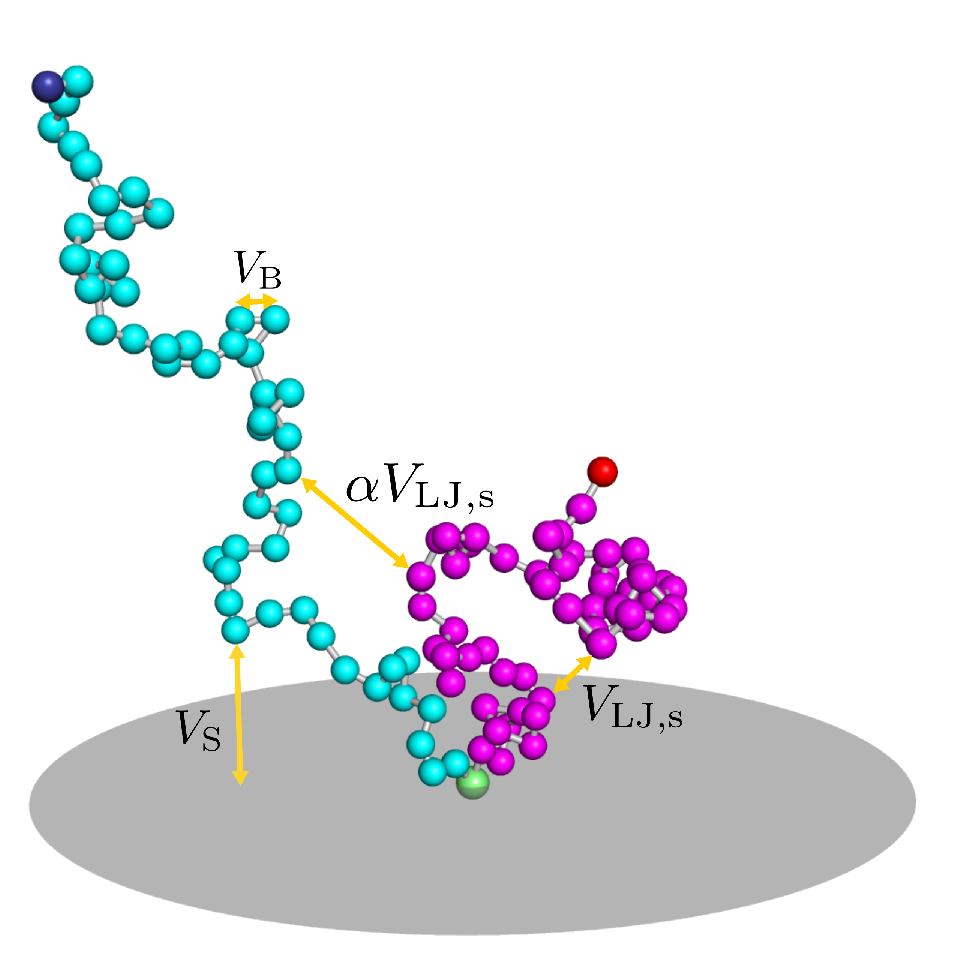}}
\caption{\label{fig:model}%
Model of a coarse-grained linear flexible 
copolymer 
chain centrally grafted to a homogeneous substrate. The grafted monomer is 
green; magenta and cyan monomers help distinguish the two branches of the 
polymer chain. The respective end monomers are colored in red and blue.}
\end{figure}

For our study of a diblock copolymer-substrate system, we employ
a coarse-grained model of a linear flexible polymer chain with an odd 
number of monomers, $N=111$. The central monomer is grafted to a homogeneous 
substrate (see Fig.~\ref{fig:model}), creating two polymer branches (55 
monomers each)
interacting with each other and with the substrate. 
For a given conformation $\mathbf{X}=(\mathbf{r}_1,\mathbf{r}_2,\ldots,
\mathbf{r}_{(N-1)/2},\mathbf{0},\mathbf{r}_{(N+3)/2},\ldots,\mathbf{r}_{N-1},
\mathbf {r}_N)$, the total energy is
given by
\begin{equation}
\label{eq:mod}
E(\mathbf{X})=E_\mathrm{NB}(\mathbf{X})+E_\mathrm{IC}(\mathbf{X})+
E_\mathrm{B}(\mathbf{X})+E_\mathrm{S}(\mathbf{X}),
\end{equation}
where $E_\mathrm{NB}$ is the intrachain contribution from nonbonded 
monomers interacting with each other within the individual branches, 
$E_\mathrm{IC}$ accounts for the interchain interaction between 
monomers of the separate branches, $E_\mathrm{B}$ denotes the energy 
associated with the interaction between bonded monomers,
and $E_\mathrm{S}$ is the interaction of the monomers with the substrate.
The intrachain contribution from nonbonded 
monomers 
interacting with each other in each branch is given by
\begin{eqnarray}
E_\mathrm{NB}(\mathbf{X})&=&
\Bigg(\sum\limits_{n=1}^{(N-3)/2}\sum\limits_ {m=n+2}^{(N+1)/2}
V_\mathrm{LJ,s}(r_{nm})+\nonumber\\
&&\sum\limits_{n=(N+1)/2}^{N-2}\sum\limits_{m=n+2}^{N}
V_\mathrm{LJ,s}(r_{nm})\Bigg).
\end{eqnarray}
For the pairwise interaction of monomers at a distance $r$ we use a shifted 
Lennard-Jones (LJ)
potential
\begin{equation}
\label{eq:nonbondedpotential}
V_{\mathrm{LJ,s}}(r) = 
\begin{cases} 
V_{\mathrm{LJ}}(r) -  V_{\mathrm{shift}},& r < r_c, \\
0,  & \text{otherwise},
\end{cases}
\end{equation}
where $V_{\mathrm{LJ}}(r)$ refers to the standard 12-6 expression
\begin{equation}
\label{eq:lennardjonespotential}
V_{\mathrm{LJ}}(r)= 4\varepsilon_\mathrm{LJ}\left[ \left( 
\frac{\sigma}{r}\right)^{12} - \left( \frac{\sigma}{r}\right)^{6} \right].
\end{equation}
A cutoff is applied at $r_c = 2.5\sigma$, where $\sigma$ is the van der Waals 
radius, and the constant shift $V_{\mathrm{shift}} \equiv 
V_{\mathrm{LJ}}(r_c)$ avoids a discontinuity in the potential. The minimum 
location of the potential is $r_0=2^{1/6}\sigma$ and sets the length scale of 
our model. The LJ interaction strength $\varepsilon_\mathrm{LJ}$ is chosen as 
the overall energy scale of the model. Both parameters are conveniently set 
to unity in our simulations and in the statistical analysis.

The interchain interaction between monomers of the different branches is 
defined as
\begin{equation}
E_\mathrm{IC}(\mathbf{X})= \alpha  
\sum\limits_{n=1}^{(N-1)/2}\sum\limits_{m=(N+3)/2}^N 
V_{\mathrm{LJ,s}}(r_{nm}),
\end{equation}
where the 
parameter $\alpha$ can be interpreted as an effective solvent quality 
parameter and 
controls the interaction strength between pairs of monomers belonging to the 
different polymer branches. For $\alpha>1$, interchain monomer-monomer 
interaction is favored (``poor solvent''), whereas for $\alpha<1$ it is 
suppressed (``good solvent''). In this study we only consider the latter case.

The interaction between bonded monomers is given by 
\begin{equation}
E_\mathrm{B}(\mathbf{X})=\sum\limits_{n=1}^{N-1} 
V_\mathrm{B}(r_{n\,n+1})
\end{equation}
with
\begin{equation}
V_\mathrm{B}(r)= -\frac{1}{2}KR^2 \mathrm{ln} \left[ 1 - \left( 
\frac{r-r_0}{R}\right)^{2} \right] + V_\mathrm{LJ,s}(r),
\end{equation}
where the first term is the finitely extensible nonlinear elastic (FENE) 
potential~\cite{bird1,kremer1,milchev1} that limits bond fluctuations to the 
range 
$[r_0-R, r_0+R]$. We set the 
parameter values to $K = (98/5)\varepsilon_{\mathrm{LJ}}/r_0^2$ and $R = 
(3/7)r_0$. 

For the interaction of each monomer except the grafted one with the 
impenetrable homogeneous substrate covering the entire subspace 
$z\le 0$, we employ an integrated LJ potential. A monomer located at the 
height $z>0$ above the surface of the substrate interacts with every point in 
the continuous substrate via a standard LJ potential. Integration over the 
negative half-space yields
\begin{equation}
\label{eq:surfacepotential}
V_\mathrm{S}(z)= \varepsilon_\mathrm{S} \left[ \frac{2}{15} 
\left(\frac{\sigma}{z}\right)^9 - 
\left(\frac{\sigma}{z}\right)^3 \right]
\end{equation}
with the surface attraction strength $\varepsilon_{\mathrm{S}}$.
The energy of the interactions of all nongrafted monomers in the  polymer 
chain with the substrate is given by
\begin{equation}
E_\mathrm{S}(\mathbf{X})=\sum\limits_{\substack{n=1\\n\neq (N+1)/2}}^N 
V_\mathrm{S}(z_n).
\end{equation}
In our study of the 111mer with the 56th monomer grafted to the substrate, we 
set $\alpha = 0.5$ to investigate the impact of different energy scales 
governing interchain and intrachain monomer-monomer interactions. These 
compete with attractive monomer-substrate interactions. We consider different 
cases represented by an array of surface attraction strength values 
$\varepsilon_\mathrm{S}\in [0.0,0.5,1.0,1.5,3.0,5.0]$.
\subsection{Replica-exchange Monte Carlo simulations}
Despite the crucial role of the density of states in the microcanonical 
analysis of a system, its precise estimation is 
challenging. An advanced stochastic simulation scheme, 
replica-exchange (parallel-tempering) Monte 
Carlo~\cite{sw1,huku1,huku2,geyer1} has proven sufficiently efficient 
for this purpose, though~\cite{ab1}. In the conventional Metropolis Monte 
Carlo method, sampling follows the single Boltzmann 
microstate distribution associated with a fixed canonical temperature. 
Parallel tempering, however, as a generalized-ensemble method, samples the 
entire state space across multiple temperatures based on the product of 
the corresponding microstate probability distributions. 
In the parallel simulation of the replicas of the system, 
each computation thread $i = 1,2,\ldots,I$ performs Metropolis sampling at 
a unique canonical thermal energy $\beta_{\mathrm{can},i} \in 
[\beta_{\mathrm{min}}, \beta_{\mathrm{max}}]$, where $\beta_{\mathrm{can}} = 
1/k_{\mathrm{B}}T_{\mathrm{can}}$. 

The general form of the acceptance probability for a Markov process is 
\begin{equation}
\label{eq:acceptanceprob}
a(\mathbf{X} \rightarrow \mathbf{X'}) = \mathrm{min} 
\left(1, \sigma(\mathbf{X}, \mathbf{X'}) w(\mathbf{X} \rightarrow 
\mathbf{X'})\right),
\end{equation}
where $\sigma(\mathbf{X}, \mathbf{X'})$ is the ratio of forward and 
backward selection probabilities, and $w(\mathbf{X}, \mathbf{X'})$ is 
the ratio of microstate probabilities.
In our study, we only use the displacement update for monomers, where a random 
shift by a monomer is attempted. This is an ergodic update, and 
$\sigma(\mathbf{X},\mathbf{X'})=1$. 

In between swaps among 
neighboring threads, we perform standard Metropolis sampling. Updates in 
the $i$th thread are 
accepted with the probability
\begin{equation}
\label{eq:microstateprob}
w_\mathrm{M}=(\mathbf{X} \rightarrow \mathbf{X'}) = 
e^{-\beta_{\mathrm{can},i}[E(\mathbf{X'}) - E(\mathbf{X})]}.
\end{equation}
Replicas are swapped
between neighboring threads every 2000 Metropolis sweeps (each sweep 
corresponds to 111 random displacement updates). In a typical simulation, a 
total of $5\times 10^9$ sweeps were performed in each thread. The acceptance 
probability for the exchange of replicas $\mathbf{X}$ and $\mathbf{X'}$ 
between threads at inverse simulation temperatures $\beta_{\mathrm{can},i}$ 
and $\beta_{\mathrm{can},j}$ is given by
\begin{eqnarray}
\label{eq:exchangeprob}
&&\hspace*{-5mm}a_\mathrm{PT}(\mathbf{X} \leftrightarrow \mathbf{X'}; 
\beta_{\mathrm{can},i}, \beta_{\mathrm{can},j}) = \nonumber\\
&&\mathrm{min} \left(1, \mathrm{exp} \left\{ -(\beta_{\mathrm{can},i} -  
\beta_{\mathrm{can},j})[E(\mathbf{X'}) - E(\mathbf{X})] \right\} \right).
\end{eqnarray}
The selection of an efficient temperature set with sufficient overlap of the 
energy histograms of neighboring threads is vital for the construction of 
the 
density of states. We use a simple scheme for the determination of suitable 
temperatures that works as follows~\cite{huku3,katz1}. 
For a simulation thread $i$, 
the canonical thermal energy is initialized as $\beta_{\mathrm{can},i} = 
\beta_{\mathrm{min}}G^{i-1}$, where $G = (\beta_{\mathrm{max}} / 
\beta_{\mathrm{min}}) ^{1/(I-1)}$ for a total number of $I$ threads at the 
limits $\beta_{\mathrm{min}}$, $\beta_{\mathrm{max}}$. After a test run, the 
temperature is modified according to the acceptance rate of the replica 
exchanges. We found that acceptance rates between $20\%$ and $80\%$ are 
reasonable. Typical parallel-tempering simulations included $I=64$ 
threads.
\subsection{Microcanonical histogram reweighting}
Since simulations in the individual threads are based on the Metropolis 
criterion, only the energy range most relevant at the given simulation 
temperatures of this thread is sampled appropriately. Therefore, only a 
fragment of the density of states is obtained from these simulations at each 
temperature. Since Monte Carlo simulations do not provide absolute, but only 
relative, estimates of entropies and free energies, combining 
these fragments for the reconstruction of the density of states over the  
entire 
desired energy range is a nontrivial task. A useful method to achieve this  
goal 
is multihistogram reweighting that yields a good estimate of the density of 
states in an iterative process~\cite{swendsen1,swendsen2}. 

Here we follow a different approach, microcanonical histogram reweighting, 
which is an 
efficient and reliable method for the direct, precise estimation of the 
inverse temperature $\beta(E)$ and higher-order derivatives of the 
microcanonical entropy~\cite{mb2025}. 

Considering a uniformly discretized energy histogram with a bin width 
$\Delta E$, we define the $i$th estimator for the microcanonical inverse 
temperature to be
\begin{equation} 
\label{eq:betaestimator}
\hat{\beta}_i(E) = k_{\mathrm{B}} \left[\ln h_i(E) - \ln h_i(E - \Delta E) 
\right] / \Delta E + 1/T_{\mathrm{can},i}.
\end{equation}
The variance for the estimator $\hat{\beta}_i$,
\begin{eqnarray} 
\label{eq:errorweight}
\sigma^2_{\hat{\beta}_i} &=& \sigma^2_{\ln h_i}(E) + \sigma^2_{\ln h_i}(E - 
\Delta E) \nonumber\\
&=& \frac{h_i(E) + h_i(E - \Delta E)}{h_i(E)h_i(E - \Delta E)},
\end{eqnarray}
is used for the introduction of error weights $w_i(E) = 
1/\sigma^2_{\hat{\beta}_i}$. The reweighted inverse temperature is 
obtained by combining the estimators $\hat{\beta}_i$ for all simulation 
threads:
\begin{equation}
\beta_{\mathrm{rew}}(E) = \frac{\sum_{i=1}^{I}  
w_i(E)\hat{\beta}_i(E)}{\sum_{i=1}^{I} w_i(E)}.
\end{equation}
This estimator can be improved further by B\'ezier 
smoothing~\cite{bezier1,gordon1,mbbook1}. Density of states and microcanonical 
entropy can be reconstructed by simple numerical integration, but this is 
unnecessary if the microcanonical inflection-point method is employed and the  
scheme described in the previous section is used for the identification of 
phase transitions. The advantage of this reweighting method is that fewer 
numerical derivatives are needed for the identification of higher-order 
transitions, improving the quality of these signals.
\subsection{Generalized microcanonical inflection-point analysis method}
In contrast to the conventional method for identifying phase transitions 
by nonanalyticities of thermodynamic quantities in the 
thermodynamic limit, the generalized microcanonical inflection-point analysis 
method~\cite{qb1} applies to complex systems of any size. The method 
incorporates the principle of minimal 
sensitivity~\cite{stevenson1,stevenson2} into microcanonical 
thermodynamics~\cite{gross1} to classify transitions. 
Despite its name, the method is not associated with 
the microcanonical ensemble. All quantities used for the analysis are 
functions of the system energy $E$, though. 

For the identification and 
classification of transitions, we employ the 
microcanonical Boltzmann entropy 
\begin{equation}
S(E) = k_\mathrm{B} \ln\,g(E),
\end{equation}
where $g(E)$ is the density of states, and the derivatives of $S$ 
as functions of $E$. We denote the derivatives by Greek symbols, 
$\beta(E)=dS(E)/dE$, $\gamma(E)=d^2S(E)/dE^2$, $\delta(E)=d^3S(E)/dE^3$, etc. 
The first derivative $\beta(E)$ is the inverse microcanonical temperature 
and can be used to relate transition signals obtained by microcanonical 
analysis to results of other approaches such as canonical 
statistical analysis 
or experimental data.

Transitions 
cause changes in the monotonic behavior of 
these quantities. Consequently, the least-sensitive inflection point at a 
transition energy $E_\mathrm{tr}$ signals a phase transition. For practical 
purposes, it is convenient to determine the extremum in the next-higher 
derivative. Therefore, transitions 
can be classified based on the order of the derivative that 
exhibits such an extremal point. A transition of odd order 
$(2n-1)$, with $n$ being a positive integer corresponds to a positive local 
minimum in the $(2n-1)$th derivative of $S(E)$,
\begin{equation}
\left. \frac{d^{(2n-1)}S(E)}{dE^{(2n-1)}} 
\right|_{E=E_{\mathrm{tr}}}>0, 
\label{eq:odd_order_trans}
\end{equation}
and a transition of even order $2n$ is characterized by a negative local 
maximum in the $2n$th derivative,
\begin{equation}
\left. \frac{d^{2n}S(E)}{dE^{2n}} \right|_{E=E_{\mathrm{tr}}}<0.
\label{eq:even_order_trans}
\end{equation}
This approach to classifying phase transitions is reminiscent of the original 
scheme by Ehrenfest, in which a nonanalyticity in the lowest order of  a 
derivative of the free enthalpy with respect to at least one of its natural 
thermodynamic state variables determines 
the order of the corresponding phase transition~\cite{ehrenfest1}.
\section{Phase Transitions in the Copolymer-Substrate Systems}
\label{sec:result}
In the following, we analyze the transition behavior of  
copolymer-substrate systems with the microcanonical inflection-point approach. 
We characterize the conformational evolution of the polymer chains 
in the phase space and examine canonical structural quantities to discern the 
specific morphologies associated with each phase. In our simulations, 
we set $k_\mathrm{B}\equiv 1$. On this scale, the 
canonical inverse thermal energy $\beta_{\mathrm{can}}$ is identical to the 
inverse canonical heat-bath temperature. Hence, we can conveniently associate 
with each other transition signals identified in both microcanonical and 
canonical statistical analyses. 
\subsection{Analysis of microcanonical inflection points}
\label{sec:micro}
\begin{figure*}
\centerline{\includegraphics[width=17.6cm]{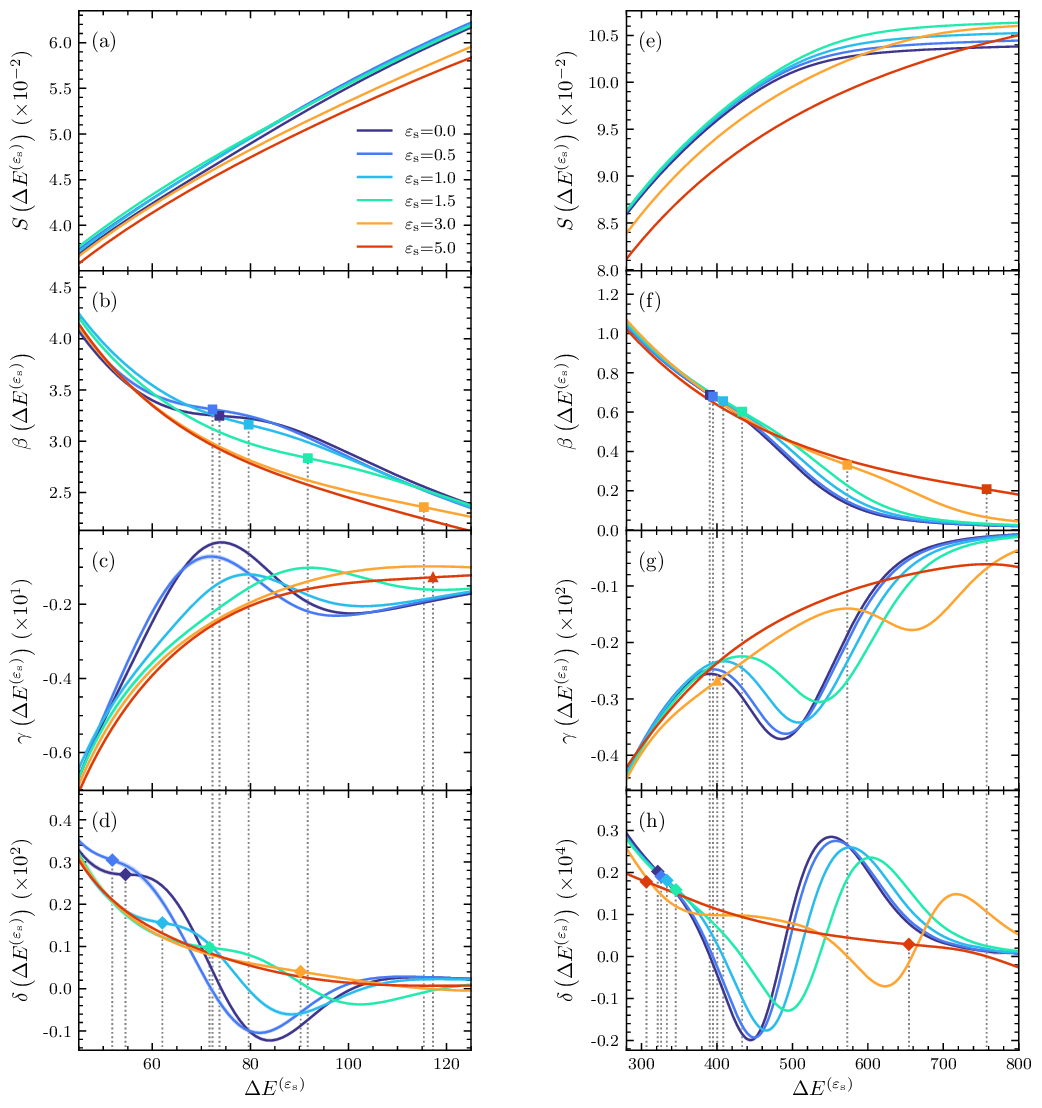}}
\caption{\label{fig:microcanInflectionpoints}%
Microcanonical entropy $S(E)$ and its derivatives up to the third 
order, plotted as functions of the reduced energy $\Delta 
E^{(\varepsilon_\mathrm{s})}$ for selected surface interaction strengths 
$\varepsilon_\mathrm{s}$. Second-, third-, and fourth-order transition signals 
are denoted by squares, triangles, and diamonds, respectively. The left panels 
span the low-energy regime $\Delta E^{(\varepsilon_\mathrm{s})} \in 
[45,125]$, while the right panels cover the high-energy regime $\Delta 
E^{(\varepsilon_\mathrm{s})} \in [280,800]$. Error bars obtained by 
averaging over multiple independent simulations are smaller than the line 
widths of the curves.}
\end{figure*}

Figure~\ref{fig:microcanInflectionpoints} shows the microcanonical entropy 
$S(E)$ 
and its derivatives up to third order for selected values of 
$\varepsilon_\mathrm{s}$. The quantities are plotted as functions of the 
reduced energy 
$\Delta E^{(\varepsilon_\mathrm{s})} = E-E^{(\varepsilon_\mathrm{s})}_0$, 
where $E$ is the microstate energy for a 
given conformation and $E^{(\varepsilon_\mathrm{s})}_0$ is the 
lowest energy (tentative ground-state energy) found in the simulations
at surface interaction strength $\varepsilon_\mathrm{s}$. 
The 
least-sensitive inflection points are marked by different symbols: Dots, 
squares, triangles, and diamonds indicating first-, second-, third-, 
and fourth-order transitions, respectively. All transitions and their 
order determined by microcanonical inflection-point  
analysis
are listed in Table~\ref{tab:transitions}.
\begin{table}[t]
\centering
\setlength{\tabcolsep}{12pt}
\begin{tabular}{c|cccc}
\hline
\raisebox{-0.1cm}{$\varepsilon_\mathrm{s}$} & \raisebox{-0.1cm}{$\beta$} & 
\raisebox{-0.1cm}{$\Delta E^{(\varepsilon_\mathrm{s})}$} & 
\raisebox{-0.1cm}{$E$} & \raisebox{-0.1cm}{order} \\ [0.2cm]
\hline
0.0 & 3.57 & 54.55 & -483.37 & 4 \\
    & 3.25 & 73.69 & -464.23 & 2 \\
    & 0.88 & 321.41 & -216.51 & 4 \\
    & 0.69 & 390.52 & -147.40 & 2 \\
\hline
0.5 & 3.73 & 51.85 & -492.96 & 4 \\
    & 3.31 & 72.27 & -472.53 & 2 \\
    & 0.87 & 326.00 & -218.80 & 4 \\
    & 0.68 & 394.81 & -149.99 & 2 \\
\hline
1.0 & 3.48 & 62.06 & -500.29 & 4 \\
    & 3.16 & 79.65 & -482.71 & 2 \\
    & 0.85 & 333.58 & -228.77 & 4 \\
    & 0.66 & 408.33 & -154.02 & 2 \\
\hline
1.5 & 3.13 & 71.68 & -514.05 & 4 \\
    & 2.84 & 91.71 & -494.02 & 2 \\
    & 0.82 & 345.46 & -240.26 & 4 \\
    & 0.60 & 433.39 & -152.34 & 2 \\
\hline
3.0 & 2.64 & 90.24 & -588.60 & 4 \\
    & 2.36 & 115.38 & -563.46 & 2 \\
    & 0.66 & 400.27 & -278.57 & 3 \\
    & 0.33 & 572.64 & -106.20 & 2 \\
\hline
5.0 & 2.22 & 117.22 & -758.51 & 3 \\
    & 0.92 & 306.49 & -569.24 & 4 \\
    & 0.28 & 654.41 & -221.33 & 4 \\
    & 0.21 & 757.39 & -118.34 & 2 \\
\hline
\end{tabular}
\caption{\label{tab:transitions}%
Inverse microcanonical transition temperatures $\beta$, reduced and 
total microstate energies, $\Delta E^{(\varepsilon_\mathrm{s})}$ and $E$, 
respectively, and the order of the transitions identified by microcanonical 
inflection-point analysis of the results obtained in simulations at 
selected surface interaction strengths $\varepsilon_\mathrm{s}$.}
\end{table}

As can be seen in the low-energy regime (left panels of 
Fig.~\ref{fig:microcanInflectionpoints}), the least-sensitive inflection 
points in the $\beta$ curves reveal a robust sequence of second-order phase 
transitions. These 
signals correspond to the combined freezing and aggregation transition of the 
polymer branches adsorbed to the substrate, which will be discussed in more 
detail in the structural analysis section. A notable deviation emerges at 
$\varepsilon_\mathrm{s} = 5$, where the inflection point migrates to the 
$\gamma$ curve, indicating a third-order transition.   
It is shadowed by a
fourth-order transition except at $\varepsilon_\mathrm{s} = 5$, where this 
additional transition signal is absent (at least up to fourth order). 
Generally, for $\varepsilon_\mathrm{s}>0$, the inflection points 
shift to higher energies and correspondingly lower $\beta$ values (or higher 
temperatures) as the surface attraction strength increases. In 
the strict limit of zero surface interaction ($\varepsilon_\mathrm{s}=0$), 
where the effect of the substrate is solely volume exclusion and, therefore, 
additional internal symmetries due to surface attraction are absent, both 
transitions occur at slightly higher energies compared to a weak but nonzero 
surface attraction strength ($\varepsilon_\mathrm{s} = 0.5$). 

The second prominent transition sequence occurs in the high-energy regime, 
as shown in the right panels of Fig.~\ref{fig:microcanInflectionpoints}. A 
consistent second-order phase transition is present at all simulated 
$\varepsilon_\mathrm{s}$ values, characterized by a monotonically increasing 
transition energy. Similar to the low-energy behavior, these transitions 
feature associated higher-order transition pairs. Despite a dominance of 
fourth-order signals, a sole third-order transition occurs at 
$\varepsilon_\mathrm{s}=3$. Strikingly, the transition energy of these 
higher-order and second-order transition lines converge up to 
$\varepsilon_\mathrm{s}=3$. For $\varepsilon_\mathrm{s}=5$ the transition 
behavior changes as an 
additional fourth-order signal appears, suggesting that the 
original fourth-order transition line in $(\beta,\varepsilon_\mathrm{s})$ space 
bifurcates between these two $\varepsilon_\mathrm{s}$ values. The general 
transition behavior is characterized by the competition of complex, 
combined entropic and energetic effects associated with the expected 
coil-globule and adsorption transitions. For deeper insights, 
we now turn to a detailed 
analysis of the structural polymer properties in the individual phases.
\subsection{Conformational statistical analysis} 
\label{sec:canonical}
\begin{figure}
\centerline{\includegraphics[width=8.8cm]{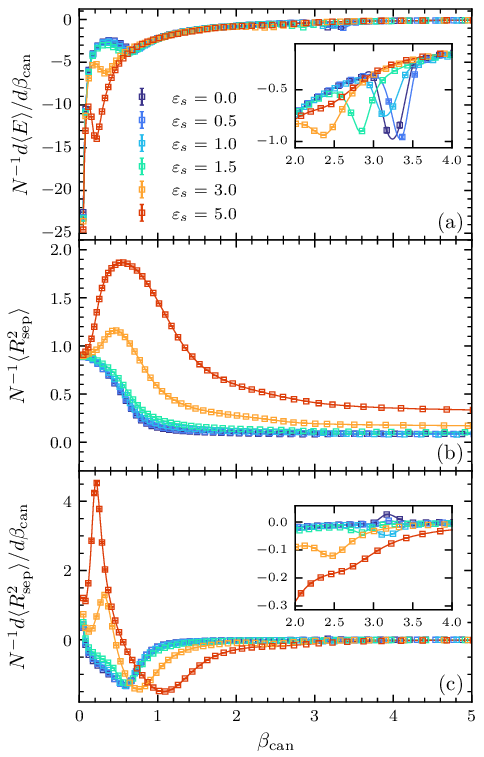}}
\caption{\label{fig:canonicalquantities}%
(a) Energy fluctuations $d\langle E \rangle / 
d\beta_{\mathrm{can}}$, (b) average square separation distance $\langle 
R_{\mathrm{sep}}^2 \rangle$, and (c) its corresponding 
thermal fluctuations $d\langle R_{\mathrm{sep}}^2 \rangle / 
d\beta_{\mathrm{can}}$ as functions of the canonical inverse temperature 
$\beta_{\mathrm{can}}$ for 
various substrate attraction strengths $\varepsilon_\mathrm{s}$. Error bars 
shown in this and the following figure were 
estimated by the jackknife method~\cite{mbbook1,miller1,efron1}. They are 
smaller than the symbol sizes.}
\end{figure}

Canonical statistical analysis of order-parameter averages and  
fluctuations can be helpful for a better understanding of the conformational 
behavior of the polymer chain in response to different environmental 
conditions. 
In Fig.~\ref{fig:canonicalquantities} we have plotted energy 
fluctuations $d\langle E\rangle/d\beta_\mathrm{can}$ as well as the average 
square separation distance $\langle R^2_\mathrm{sep}\rangle$ and its thermal 
fluctuations $d\langle R^2_\mathrm{sep}\rangle/d\beta_\mathrm{can}$ as 
functions of the canonical inverse temperature $\beta_{\mathrm{can}}$ for 
the different values of the adsorption strength parameter.

In the thermodynamic limit, phase transitions are 
characterized by nonanalyticities in response quantities, which for finite 
systems are relegated to local extrema. Given that the 
internal energy decreases monotonically as a function of 
$\beta_{\mathrm{can}}$, we identify transition signals from the negative 
minima in the energy fluctuation $d\langle E \rangle / 
d\beta_{\mathrm{can}}$. 
Figure~\ref{fig:canonicalquantities}(a) captures two transition 
sequences corresponding to the second-order transitions found in our 
microcanonical analysis. The third-order freezing transition at 
$\varepsilon_\mathrm{s}=5$ is, however, completely absent, as are all other 
third- or fourth-order transitions. This absence explicitly demonstrates how 
fluctuations on smaller 
scales, required for
the detection of higher-order phase transitions in finite systems, are 
averaged out in the conventional canonical statistical analysis approach.

Specific order parameters can help overcome this problem. For this 
purpose, we introduce the average square 
separation distance $\langle R^2_\mathrm{sep}\rangle$, plotted in
Fig.~\ref{fig:canonicalquantities}(b). It is defined as the canonical average 
of the distance between the centers of mass of the individual branches. 
A 
rapid increase in this quantity corresponds to an increased spatial 
separation of 
the two polymer segments. Consequently, structural phase transitions are 
indicated by positive maxima and negative minima in the response quantity 
$d\langle R_{\mathrm{sep}}^2 \rangle / d\beta_{\mathrm{can}}$. As shown in 
Fig.~\ref{fig:canonicalquantities}(c), analyzing these structural 
fluctuations successfully reproduces the two transition lines observed in the 
fluctuations of energy. Moreover, two additional canonical transition signals 
emerge at higher substrate interaction strengths at temperatures close to the 
transition temperatures identified by microcanonical 
inflection-point analysis for the
higher-order transitions at
$\beta= 0.66$ for $\varepsilon_\mathrm{s}=3$ and at 
$\beta= 0.92$ for $\varepsilon_\mathrm{s}=5$, respectively.
Canonical 
analysis is subject to inherent ambiguities arising from finite-size effects. 
Consequently, for systems of finite size, the locations of extrema of 
energetic and structural fluctuations do not exactly coincide with the 
estimates from microcanonical analysis. In the canonical approach, 
fluctuation peaks are substantially broadened, causing uncertainties for 
precisely locating transition points. Conversely, microcanonical 
inflection-point analysis resolves these inconsistencies and identifies 
higher-order transitions that may remain hidden in the canonical framework 
unless appropriate order parameters are introduced and investigated.
\subsection{Conformational transition behavior}
\label{sec:conformation}
\begin{figure*}
\centerline{\includegraphics[width=17.6cm]{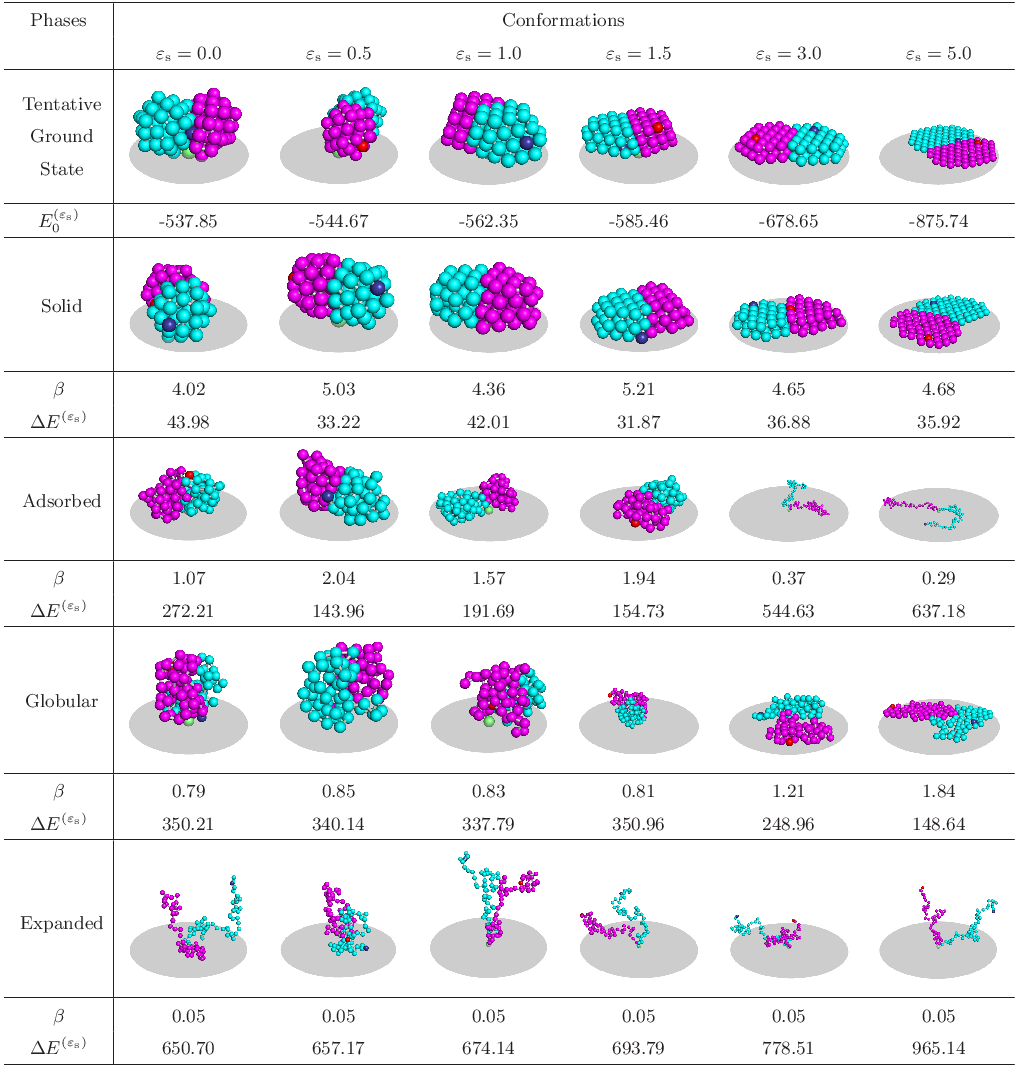}}
\caption{\label{fig:conformations}%
Typical conformations with their reduced energies $\Delta 
E^{(\varepsilon_\mathrm{s})}$ and corresponding 
microcanonical inverse temperatures $\beta$. Also shown are the tentative 
ground-state conformations identified in the parallel-tempering simulations. 
The two branches of the polymer chain are colored differently.}
\end{figure*}
For polymers grafted to a substrate, we expect the competition of three 
major processes: structural collapse, crystallization, and adsorption to the 
substrate. Representative conformations 
for each structural phase at the different surface interaction strengths we 
simulated are shown in Fig.~\ref{fig:conformations}. 

While freezing 
transitions from liquid to solid states are readily observed in 
energy fluctuations, the identification of structural transitions in which 
entropic and energetic effects compete with each other requires 
additional 
structural order parameters. For this purpose, we introduce the number 
of contacts between monomers, $N_\mathrm{mm}$, and the number of contacts 
between monomers and the substrate, $N_\mathrm{ms}$. A monomer-monomer 
contact is considered established if the distance between nonbonded monomers 
is smaller than $1.1\,r_0$. For monomer-surface contacts, the threshold we 
chose is $1.05\,r_0$. Defining different thresholds is necessary 
as the locations of the potential energy minima 
for the original and integrated Lennard-Jones potentials differ.

\begin{figure}
\centerline{
\includegraphics[width=8.8cm]{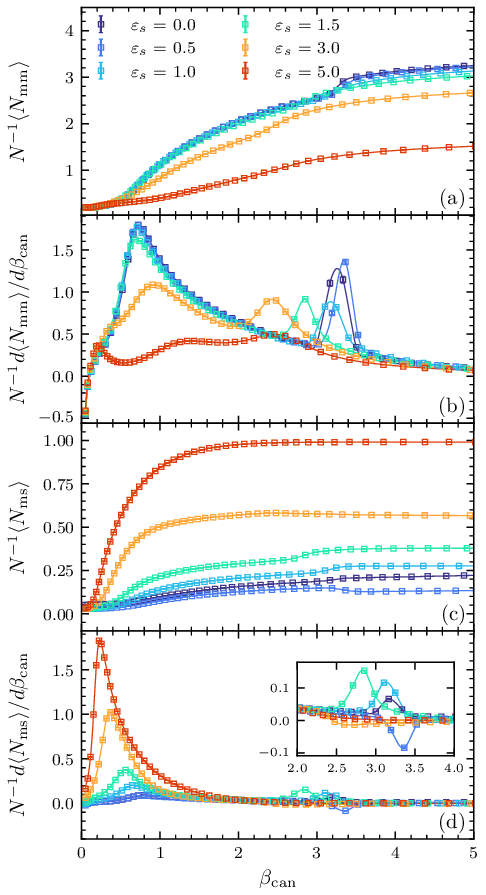}}
\caption{\label{fig:contactnumbers}%
Contact numbers and their corresponding thermal fluctuations for various 
substrate attraction strengths $\varepsilon_\mathrm{s}$ plotted as functions 
of the canonical inverse temperature $\beta_{\mathrm{can}}$: (a) 
average number of monomer-monomer contacts 
$\langle N_\mathrm{mm}\rangle$, (b) 
$d\langle N_\mathrm{mm} \rangle / d\beta_\mathrm{can}$, (c) 
average number of monomer-surface contacts $\langle N_\mathrm{ms} 
\rangle$, and 
(d) $d\langle N_\mathrm{ms} \rangle / d\beta_\mathrm{can}$.}
\end{figure}

Average numbers of contacts and their fluctuations are shown in 
Fig.~\ref{fig:contactnumbers}. Generally, an abrupt 
increase in $\langle N_\mathrm{mm} \rangle$ or 
$\langle N_\mathrm{ms} \rangle$ explicitly signals a collapse transition from 
the expanded coil to the globular phase or an adsorption to the surface of 
the substrate, respectively.
\begin{figure}
\centerline{\includegraphics[width=8.8cm]{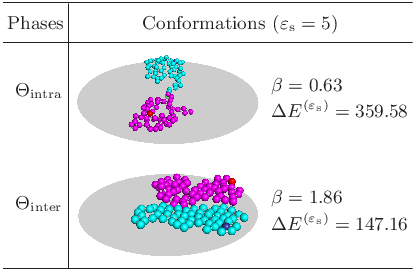}}
\caption{\label{fig:twocollapses}%
Typical conformations after intrachain $\Theta_{\mathrm{intra}}$ and 
interchain $\Theta_{\mathrm{inter}}$ collapse, respectively, at 
$\varepsilon_\mathrm{s}=5.0$.}
\end{figure}

Cooling the polymer-substrate system from high temperatures reveals two
competing pathways dependent on the surface interaction strength 
$\varepsilon_\mathrm{s}$. By cross-referencing Table~\ref{tab:transitions} 
and Fig.~\ref{fig:contactnumbers}, we can characterize the two  
transition lines located in the high-energy regime of our microcanonical 
results. For weak substrate interactions, the copolymer undergoes a collapse 
transition prior to adsorption; conversely, strong surface attraction reverses 
this sequence.

The collapse transition line originates as a second-order transition at  
$\beta = 0.69$ for a noninteracting substrate ($\varepsilon_\mathrm{s}=0$). 
As the surface attraction is increased, this transition point systematically 
shifts toward lower $\beta$ values while retaining its second-order nature. 
Strikingly, at $\varepsilon_\mathrm{s}=3$, the collapse becomes a third-order 
transition at $\beta=0.66$. It shifts toward higher $\beta$ values 
and mitigates to a fourth-order transition for 
$\varepsilon_\mathrm{s}=5$. Interestingly, strong substrate coupling 
($\varepsilon_\mathrm{s}=5$) induces a secondary fourth-order collapse 
transition earlier in the cooling process at $\beta=0.28$. This is due to the 
interchain coupling of the two homopolymer branches. As illustrated in 
Fig.~\ref{fig:twocollapses}, increasing $\beta$ causes the copolymer to first 
undergo an intrachain collapse into phase $\Theta_{\mathrm{intra}}$, 
followed subsequently by an interchain collapse into the fully compact 
$\Theta_{\mathrm{inter}}$ phase.

For $\varepsilon_\mathrm{s}=0$, we observe a fourth-order  
adsorption transition at $\beta=0.88$. Even though the polymer experiences no 
attraction from the substrate, the combined constraints of the central 
grafting point and excluded-volume interactions induce an effective surface 
attachment during chain collapse. As $\varepsilon_\mathrm{s}$ increases, the 
inverse transition temperature decreases monotonically. 
The transition persists to be of fourth-order until 
$\varepsilon_\mathrm{s}=3$, where the adsorption transition at $\beta=0.33$ 
precedes the collapse transition and turns into a 
second-order transition. At the strongest surface attraction 
($\varepsilon_\mathrm{s}=5$), this second-order adsorption is pushed to an 
even lower inverse temperature of $\beta = 0.21$.

In the low-energy regime, the polymer-substrate system is expected to undergo 
a freezing transition as it approaches its global energy minimum. The 
pronounced minima in the canonical energy fluctuations [$2.0 < \beta < 4.0$, 
Fig.~\ref{fig:canonicalquantities}(a)] indicate that the second-order 
transition line identified in the microcanonical analysis corresponds to this 
freezing event. However, at strong substrate attraction 
($\varepsilon_\mathrm{s}=5$), the transition mitigates to third order, and the 
corresponding fluctuation peak is completely suppressed, as shown in 
the inset of Fig.~\ref{fig:canonicalquantities}(a). 

It is well known that simple, coarse-grained models of flexible
polymer chains with matching length scales for bonded and nonbonded 
interactions favor the formation of icosahedral structures in the ground
state at ``magic'' chain lengths such as 
$N=13,55,147,\dots$~\cite{schnabel1,schnabel2}. Since this is a useful 
reference for our study, we chose 55 monomers per branch. Therefore,  
conformations in the solid phase retain icosahedral features provided the 
interaction with the substrate is sufficiently weak 
($\varepsilon_\mathrm{s}=0$ and $0.5$), see the low-energy structures in 
Fig.~\ref{fig:conformations}. The interface between the two folded chain 
segments is minimal because of the weaker intermonomer attraction, but 
nonetheless distorts the structure formed by one of the branches. The grafted 
monomer between the two segments and the substrate also constitute steric 
constraints that suppress the formation of an icosahedral conformation 
with proper Mackay stacking~\cite{mackay1} in the outer shell of the
structure of one branch attached to the icosahedron formed by the other.

If the surface attraction is sufficiently strong ($\varepsilon_\mathrm{s} 
\geq 1$), the formation of monomer-surface contacts becomes favorable at the 
expense of monomer-monomer contacts, forcing the polymer into a multilayer 
crystalline state. The number of layers 
decreases from four at $\varepsilon_\mathrm{s}=1$ to a single monolayer 
at $\varepsilon_\mathrm{s}=5$. For intermediate attraction strengths
($\varepsilon_\mathrm{s}=1$ and $1.5$), the solid phase exhibits the typical 
mixture of hexagonal close-packed (hcp) and face-centered cubic (fcc) 
domains. For $\varepsilon_\mathrm{s}=3$ and $5$, triangular
double- and monolayered conformations dominate in the solid phase.

Analyzing the structural parameters, we observe pronounced maxima near the 
freezing transition in the fluctuation of monomer-monomer contacts $d\langle 
N_\mathrm{mm} \rangle / d\beta_\mathrm{can}$ as shown in
Fig.~\ref{fig:contactnumbers}(b), indicating the abrupt increase in 
monomer-monomer contacts. The behavior of the average number 
of monomer-surface contacts, $\langle 
N_\mathrm{ms}\rangle$, plotted in Fig.~\ref{fig:contactnumbers}(c) and the 
fluctuations about the average in Fig.~\ref{fig:contactnumbers}(d), exhibits a
highly non-trivial dependence on the surface interaction strength in this 
regime.
For the 
noninteracting substrate ($\varepsilon_\mathrm{s}=0$), a corresponding 
maximum at $\beta=3.25$ highlights a slight increase in $\langle 
N_\mathrm{ms}\rangle$ as an icosahedral structure forms in close proximity to 
the substrate. However, for weak surface attraction 
($\varepsilon_\mathrm{s}= 0.5$), $\langle N_\mathrm{ms}\rangle$  
decreases at $\beta=3.31$ in 
correspondence with a significant increase in the number of monomer-monomer 
contacts as the polymer structure becomes icosahedral. The order parameters 
are interlocked~\cite{martins1}. 

Conversely, for intermediate attractions 
($\varepsilon_\mathrm{s}= 1$ and $1.5$), the maxima in 
$d\langle N_\mathrm{ms} \rangle / d\beta_\mathrm{can}$ near the freezing 
transition signal a 
wetting transition as polymer spreads out like a water droplet on a surface. 
The transition behavior is notably different for strong attraction 
strengths ($\varepsilon_\mathrm{s}= 3$ and $5$), where adsorption dominates 
over the structural transitions. Structure formation during the liquid-solid 
and coil-globule transitions occurs in a topologically restricted space, 
i.e., in two rather than three spatial dimensions. The interlocking between 
the order parameters is released.

In our microcanonical analysis, we have also identified a fourth-order 
transition line that closely parallels the primary freezing transition line. 
For $\varepsilon_\mathrm{s}=0$ and $0.5$, the fourth-order transition is 
caused by the crystallization of the icosahedral shell. The freezing process 
of a bilayer icosahedron is known to proceed via two hierarchical 
processes~\cite{qb2}. 

The polymer first enters a pseudophase where the 
icosahedron core is established, and the surface layer is still in liquid 
form, followed by the explicit formation of the outer icosahedral shell upon a 
further increase in $\beta$. An analogous two-step stratification occurs 
within the multilayer planar phases for $\varepsilon_\mathrm{s} \geq 1$. Here, 
the primary second-order transition corresponds to crystallization 
of the bulk interior of the multilayer structure, whereas the 
subsequent fourth-order transition represents the structural ordering of the
exterior monomers located on the surface of the structure. At the maximum 
surface attraction 
($\varepsilon_\mathrm{s}= 5$), this secondary transition vanishes entirely 
because the polymer is constrained to a strictly monolayer conformation.

Simulations of shorter chains ($N=27, 55$) confirm the generality of our 
study. With 13 monomers per branch, the 27mer satisfies the next lowest 
``magic'' number, forming a branchwise core-only icosahedral solid state at 
$\varepsilon_\mathrm{s} \le 1$ without a secondary shell-freezing transition. 
Conversely, the 55mer (27 monomers per branch) avoids freezing at these low 
$\varepsilon_\mathrm{s}$ values, forming a disordered amorphous ground state.
For a longer chain ($N=141$), we observe that the inverse transition 
temperatures for the primary second-order freezing transition and its 
accompanying higher-order transition are closer to each other compared to the 
111mer, suggesting that they may merge in the thermodynamic limit. This would 
be the expected behavior as the higher-order signal is a surface effect only.
Consequently, the general thermodynamic transition features are 
comparable to the 
results discussed in detail for the 111mer and, therefore, support the 
generalization of 
our conclusions for the investigated scenarios.
\section{Summary}
\label{sec:sum}
In this study, we performed parallel generalized-ensemble replica-exchange 
Monte Carlo simulations of a coarse-grained model for a branched polymer chain 
with 111 monomers. The central monomer was grafted to a substrate. From the 
simulations, we extracted the energy histograms at the different 
canonical simulation temperatures for the reconstruction of the 
microcanonical inverse temperature. For this purpose, we employed a recently 
introduced histogram reweighting technique enabling access to all 
microcanonical quantities necessary for the generalized microcanonical 
inflection-point analysis. With this approach, phase transitions can be 
identified and classified systematically, even for systems of finite 
size.

For our study we chose a weaker interchain interaction between monomers of 
the individual branches compared to the intramolecular van der Waals forces. 
This can be understood as a solvent effect that suppresses the mixing of 
polymer structures. This enabled a more thorough study of the competition 
between the entropic and energetic effects leading to the formation of the 
structural phases and adsorption. In fact, in the compact phases, the branches 
form distinct, individual structures attached to each other and establish a 
well-defined interface between them. The investigation of 
structural transitions associated with mixing and entanglement in this 
context is certainly worth a separate study and is left to future work.  

The major result of our microcanonical analysis is the identification of two 
transition sequences in the low- and high-energy regimes, respectively, each of 
which is accompanied by a sequence of higher-order companion transitions. 
Depending on the surface attraction strength and temperature, there is 
competition between the structural phases such as separate coils, 
separate and aggregated globules, crystalline and icosahedral solids, 
and mono- versus multilayer structures. The transition sequence depends on 
the attraction strength by the substrate. For sufficiently strong attraction, 
adsorption precedes structure formation. Therefore, coil-globule and 
liquid-solid transitions occur either in all three dimensions or are limited 
to two dimensions. The combination of the transition sequences to 
transition lines and the characterization of the individual phases in a 
hyperphase diagram in the spaces of temperature (or energy) and one of the 
model parameters, such as the surface attraction strength, is an obvious 
extension of the case studies performed in this paper.   
\begin{acknowledgments}
We thank the Georgia Advanced Computing Resource Center (GACRC) at the 
University of Georgia for providing computational resources.
\end{acknowledgments}
\section*{Data Availability}
There are no publicly available research data or software
supporting this manuscript. Requests for further information
or data should be sent to the authors.
\section*{Conflicts of Interest}
The authors declare no conflicts of interest.

\end{document}